\documentclass[preprint,amsmath,amssymb]{article}
\usepackage{graphicx}
\RequirePackage{flushend}
\RequirePackage[numbers,sort&compress]{natbib}
\RequirePackage[colorlinks,citecolor=blue,urlcolor=blue,linkcolor=blue]{hyperref}
\usepackage{dcolumn}
\usepackage{bm}
\usepackage{pstricks}
\usepackage{epsfig}
\usepackage{pst-grad}
\usepackage{pst-plot}
\usepackage{authblk}
\usepackage{appendix}
\usepackage{amsmath}
\usepackage{wrapfig}
\usepackage{amssymb}
\usepackage{braket}
\usepackage{booktabs}
\usepackage[font=small,labelfont=bf]{caption}

\begin{document}

\title{Generalized Fermi Coordinates for an Earth-Attached Rotating Observer in a Weakly Curved Spacetime}

\author{${\rm H.\;Ramezani}$-${\rm Aval}$\footnote{Electronic
address:~ramezani@gonabad.ac.ir}}
\affil{Department of Physics, University of Gonabad, Gonabad, Iran}

\maketitle

\begin{abstract}
We apply the established generalized Fermi-coordinate framework to construct an explicit local spacetime metric for an observer fixed to the Earth's rotating surface in a weakly curved terrestrial background. The construction incorporates the observer's proper acceleration and the rotation of its spatial tetrad relative to Fermi--Walker transport, together with the curvature generated by the Earth's mass and angular momentum. The terrestrial gravitational model retains the mass monopole, an independent \(J_2\) mass quadrupole, and the leading gravitomagnetic spin-dipole contribution. The monopole and spin-dipole sectors are consistent with the weak-field, slow-rotation limit of the Kerr metric, while the quadrupole independently accounts for the Earth's nonspherical mass distribution. We determine the observer's proper acceleration and tetrad angular velocity, calculate the relevant curvature components, and project them onto the comoving orthonormal frame. These quantities yield an explicit local metric for an Earth-attached observer at an equatorial reference event. Its consistency is examined through appropriate limiting cases, and the characteristic magnitudes of the terrestrial contributions are estimated. Possible applications to local light propagation, freely falling particle dynamics, and field propagation are also discussed. The resulting metric provides a systematic description of the leading kinematic and gravitational contributions to the local spacetime geometry experienced by an Earth-attached observer within the adopted weak-field approximation.
\end{abstract}



\section{Introduction}\label{Sec1}

Measurements performed by observers fixed to the Earth's rotating surface, or by accelerated observers in its vicinity, are influenced not only by kinematic effects associated with rotation and acceleration but also by general-relativistic effects arising from the Earth's mass and angular momentum. Although these relativistic contributions are extremely small under terrestrial conditions, advances in measurement precision have made some of them experimentally accessible and increasingly relevant to high-precision measurements. The gravitational redshift, which arises primarily from the
Earth's gravitational potential, has been resolved in
optical-clock experiments over millimetre-scale vertical
separations~\cite{Bothwell2022} and, more recently, across
a separation of just one centimetre~\cite{Zheng2023}. Relativistic effects associated with the Earth's angular
momentum have also been tested experimentally. Gravity
Probe B and satellite laser-ranging analyses involving
LAGEOS and LARES have provided evidence for the
Lense--Thirring frame-dragging effect, with a recent
LARES-2 measurement further improving the experimental
accuracy~\cite{Everitt2011,Ciufolini2019,LARES2Nature2026}. These results demonstrate that both the mass and rotation of the Earth give rise to measurable relativistic effects, even though their experimental detection requires different techniques and levels of precision. They therefore motivate a consistent general-relativistic description of observers attached to the Earth's rotating surface, in which the kinematic effects of the observer's motion and the general-relativistic effects associated with both the Earth's mass and angular momentum are incorporated within a unified local spacetime framework.

The theoretical framework for describing the local spacetime geometry experienced by accelerated and rotating observers has been developed in several foundational works. Manasse and Misner established the expansion of the metric in Fermi normal coordinates about a reference geodesic, expressing the leading effects of spacetime curvature in terms of the Riemann tensor~\cite{Manasse1963}. This construction was extended to the proper reference frames of accelerated and rotating observers by Ni and Zimmermann~\cite{Ni1978} and by Li and Ni~\cite{Li1979}, who incorporated inertial and gravitational contributions into the local metric. These developments are also presented in the standard textbook~\cite{MTW1973}. Marzlin further investigated Fermi-coordinate constructions in weak gravitational fields for observers following general trajectories~\cite{Marzlin1994}. Building on these established frameworks, the present work provides an explicit terrestrial application for an observer attached to the Earth's rotating surface, incorporating the mass monopole, an independent \(J_2\) mass quadrupole, and the leading spin-dipole contribution into a single local metric.

The observer-adapted local metric provides a natural
framework for investigating the physical effects
experienced by accelerated and rotating observers in
flat spacetime. Its application to non-inertial observers is closely connected to the hypothesis of locality discussed by Mashhoon~\cite{Mashhoon1990}. Subsequent studies have explicitly constructed the corresponding Fermi coordinates and metric for rotating observers and employed them to investigate rotational phenomena, including the Sagnac effect, transverse Doppler effect, relativistic length measurements, and quantum-field effects~\cite{Nikolic2000,NouriZonoz2014,Ramezani2022,Ramezani2026}. While these works have developed the flat-spacetime description of rotating observers and explored several of its physical consequences, the corresponding construction in a curved background, where the observer's acceleration and rotation coexist with spacetime curvature, remains comparatively less explored.

A commonly adopted approach to describing an Earth-fixed rotating observer is to begin with a specified background spacetime and apply a Galilean rotational transformation (GRT) to obtain the metric in rotating coordinates. In the simplest case, the Minkowski metric is taken as the background, retaining the framework of special relativity while incorporating the kinematic effects associated with the observer's rotation~\cite{Rizzi,RamezaniThomas}. To account for the spacetime curvature generated by the Earth's mass, the Schwarzschild metric can instead be adopted as the background, and the rotational transformation applied to this geometry~\cite{Rindler2,Rindler,Ryder,Chang,Ashby,RamezaniSCH1,RamezaniSCH2}. A further extension consists of using the Kerr metric, or its weak-field, slow-rotation limit, which incorporates not only the mass-monopole contribution but also the gravitomagnetic effects associated with the Earth's angular momentum~\cite{Ruggiero,Camacho,Ryder,RamezaniSagnac,RamezaniKerr1,Ramezanikerr2026}. These approaches provide different levels of description of an Earth-fixed rotating observer, depending on whether the background includes only flat-spacetime kinematics, the curvature due to the Earth's mass, or both its mass and angular momentum. Although these transformations provide useful rotating-coordinate
descriptions of the corresponding background geometries, they do
not by themselves specify the local observer-adapted tetrad
construction or its rotation relative to Fermi--Walker transport.

An adequate relativistic description of the Earth's external gravitational field must distinguish the dominant mass-monopole contribution from corrections arising from its nonspherical mass distribution and angular momentum. The weak-field, slow-rotation limit of the Kerr spacetime provides an appropriate reference for the mass-monopole and leading spin-dipole contributions, the latter giving rise to the gravitomagnetic field. However, the Earth is not an exact Kerr source: its mass quadrupole, conventionally characterized by the dimensionless coefficient \(J_2\), arises from its nonspherical mass distribution and must therefore be treated independently of its angular momentum. Relativistic models of the Earth's external gravitational field and their applications to geodesy have been developed, among other works, by Kopeikin, Vlasov, and Han~\cite{Kopeikin2018}, Lämmerzahl and Perlick~\cite{Laemmerzahl2024}, and Soffel and Frutos~\cite{Soffel2016}. Building on these developments, the present study adopts a weak-field description that retains the mass monopole, an independent mass-quadrupole contribution, and the leading spin-dependent gravitomagnetic term. This formulation allows the terrestrial field to be compared with the corresponding weak-field, slow-rotation Kerr contributions without assuming that the Earth's exterior spacetime is described by the Kerr solution.

In this work, we apply the established generalized Fermi-coordinate framework to an observer fixed to the Earth's rotating surface. The main contribution is an explicit terrestrial realization in which the observer's proper acceleration and the rotation of its comoving spatial tetrad relative to Fermi–Walker transport are determined consistently with a weak-field gravitational model containing the mass monopole, an independent \(J_2\) mass quadrupole, and the leading gravitomagnetic spin-dipole contribution. We calculate the corresponding curvature components, project them onto the observer's comoving orthonormal tetrad, and combine them with the kinematical terms to obtain the local metric at an equatorial reference event. This provides a unified, explicitly evaluated local description of the leading kinematic and terrestrial gravitational contributions within the adopted approximation.

The distinction between the present construction and an Earth-centred rotating-coordinate description is that the former provides a local metric tied directly to the worldline and comoving tetrad of the observer. In this description, the observer's proper acceleration and the rotation of its spatial frame relative to Fermi–Walker transport enter as separate kinematical quantities, while the terrestrial gravitational field enters through curvature components projected onto the same comoving tetrad. The resulting metric therefore gives a unified local representation of these effects, including the contributions of the Earth's mass quadrupole and spin, within a consistently specified weak-field approximation.

Section \ref{Sec2} establishes the general mathematical framework for describing accelerated and rotating observers in curved spacetime. It introduces the observer-adapted Fermi metric, examines its limiting cases, and specifies the weak-field terrestrial background, including the Earth's mass monopole, quadrupole, and spin contributions. The resulting framework provides the basis for constructing the local metric of an Earth-attached observer in Section \ref{Sec3}.

Section \ref{Sec3} applies the general framework developed in Section \ref{Sec2} to an observer fixed to the Earth's rotating surface. It determines the observer's proper acceleration and comoving tetrad rotation, calculates the terrestrial curvature and projects it onto the comoving frame, and combines these quantities to obtain the explicit local metric at an equatorial reference event.

Section \ref{Sec4} examines the consistency and physical significance of the local metric derived in Section \ref{Sec3}. It first verifies the recovery of the flat-spacetime, static-frame, and standard Fermi-coordinate limits, and then estimates the characteristic magnitudes of the retained terrestrial contributions. It discusses possible applications to light propagation, particle dynamics, and field propagation before specifying the approximation scheme and the domain of validity of the local description.

For clarity, we distinguish the coordinate systems used in the
general construction and its terrestrial application. The
Earth-centred background Cartesian coordinates are denoted by
\((x,y,z)\), with the \(z\)-axis aligned with the Earth's angular
momentum, while \((r,\theta,\phi)\) denote the corresponding
Earth-centred spherical coordinates. In Subsection~\ref{SubSec3.2}, we
introduce a rotated Earth-centred Cartesian system \((X,Y,Z)\),
whose axes are aligned, at the equatorial reference event, with
the local radial, eastward, and northward directions, respectively;
this system is used for evaluating the background curvature.
Finally, the observer-adapted local spatial coordinates are
denoted by \((\xi,\eta,\zeta)\), corresponding to the spatial
tetrad directions \((X^{\hat 1},X^{\hat 2},X^{\hat 3})\).
These coordinates are constructed around the observer's worldline
according to the generalized Fermi-coordinate prescription
introduced in this section. This distinction is maintained
throughout the terrestrial application in Section~\ref{Sec3}.

\section{General Framework for Accelerated-Rotating Observers in a Curved Terrestrial Background}\label{Sec2}

In this section, we establish the mathematical framework for describing an accelerated and rotating observer in a curved spacetime. The construction follows the observer-adapted approach, in which the observer’s worldline and concomitant tetrad define the local reference frame, while the tetrad evolves according to Fermi–Walker transport with an additional spatial rotation relative to Fermi–Walker transport. The principal extension considered here is that the background spacetime is no longer Minkowski spacetime, but a weak-field terrestrial geometry incorporating the relevant gravitational contributions of the Earth.

We first introduce the general local metric for an accelerated-rotating observer and discuss its limiting cases. We then specify the terrestrial background and its curvature, before describing how the curvature components are incorporated into the observer-adapted metric. The general framework developed in this section will be applied to an observer attached to the Earth in Section \ref{Sec3}.

\subsection{Observer-Adapted Coordinates and the General Accelerated-Rotating Metric}\label{SubSec2.1}
Let \(z^\mu(\tau)\) denote the worldline of an observer in a spacetime
with metric \(g_{\mu\nu}\), parametrized by the observer's proper time
\(\tau\). The observer's four-velocity and four-acceleration are defined
by
\begin{equation}
u^\mu = \frac{dz^\mu}{d\tau},
\qquad
A^\mu = \frac{D u^\mu}{d\tau},
\label{eq:four_velocity_acceleration_sec2}
\end{equation}
where \(D/d\tau\) denotes covariant differentiation along the worldline.
We adopt the metric signature \((+---)\), so that
\begin{equation}
u^\mu u_\mu = c^2,
\qquad
u^\mu A_\mu = 0,
\qquad
a = \sqrt{-A^\mu A_\mu},
\label{eq:normalization_proper_accel}
\end{equation}
where \(a\) is the magnitude of the observer's proper acceleration.

An orthonormal tetrad \(e_{\hat a}{}^\mu(\tau)\) is carried by the
observer, with its timelike vector aligned with the four-velocity:
\begin{equation}
e_{\hat 0}{}^\mu = \frac{u^\mu}{c},
\qquad
g_{\mu\nu}\, e_{\hat a}{}^\mu e_{\hat b}{}^\nu
= \eta_{\hat a\hat b},
\qquad
\eta_{\hat a\hat b}
= \operatorname{diag}(1,-1,-1,-1).
\label{eq:tetrad_orthonormality_sec2}
\end{equation}

The tetrad is transported according to Fermi--Walker transport,
supplemented by a pure spatial rotation of the observer's frame. Its
evolution can be expressed in the combined form \cite{MTW1973,Ni1978}
\begin{equation}
\begin{aligned}
\frac{D e_{\hat i}{}^\mu}{d\tau}
&= -\frac{1}{c^2}
\left[
u^\mu A^\nu e_{\hat i\nu}
- A^\mu u^\nu e_{\hat i\nu}
+ c^2 \omega^{\mu\nu} e_{\hat i\nu}
\right], \\
&\omega^{\mu\nu} = -\omega^{\nu\mu},
\qquad
\omega^{\mu\nu} u_\nu = 0.
\end{aligned}
\label{eq:tetrad_evolution_sec2}
\end{equation}

Here, \(\omega^{\mu\nu}\) is an antisymmetric tensor
orthogonal to the observer's four-velocity, representing
the spatial rotation of the tetrad relative to
Fermi--Walker transport. The first two terms in the
bracket describe Fermi--Walker transport, while the
last term generates the additional spatial rotation. 

The observer-adapted coordinates are constructed by taking
the observer's worldline as the spatial origin and using
the spatial tetrad vectors to define the local spatial
coordinate directions. At each event on the worldline,
the spatial coordinates of a neighboring event are
assigned through a spacelike geodesic orthogonal to the
worldline, with its initial tangent expressed in terms of
the observer's spatial tetrad. The corresponding local
coordinates are
\begin{equation}
X^{\hat 0}=c\tau,
\qquad
X^{\hat i}=x^{\hat i}.
\label{eq:local_coords_sec2}
\end{equation}

In this local frame, the spatial components of the observer's
four-acceleration are
\begin{equation}
a_{\hat i}=-A_\mu e_{\hat i}{}^\mu.
\label{eq:acceleration_components_sec2}
\end{equation}

Similarly, the spatial components of the rotation tensor are
obtained by projection onto the observer's tetrad,
\begin{equation}
\omega^{\hat a\hat b}
=e^{\hat a}{}_\mu e^{\hat b}{}_\nu\omega^{\mu\nu},
\qquad
\omega^{\hat 0\hat a}=0.
\end{equation}
For a right-handed spatial tetrad, the corresponding
three-dimensional angular-velocity vector is defined by
\begin{equation}
\omega^{\hat i\hat j}
=-\epsilon^{\hat i\hat j\hat k}\omega_{\hat k},
\qquad
\epsilon^{\hat 1\hat 2\hat 3}=+1.
\end{equation}

The local metric in these coordinates, retaining terms through quadratic order in the spatial coordinates, takes the general accelerated-rotating form \cite{MTW1973,Ni1978,Li1979}
\begin{equation}
\begin{aligned}
g_{\hat 0\hat 0} &= \left(1+\frac{a_{\hat i}x^{\hat i}}{c^2}\right)^2 -\frac{\left|\boldsymbol{\omega}\times\mathbf{x}\right|^2}{c^2} -R_{\hat 0\hat i\hat 0\hat j}x^{\hat i}x^{\hat j} + O(|\mathbf{x}|^3), \\[4pt]
g_{\hat 0\hat i} &= -\frac{(\boldsymbol{\omega}\times\mathbf{x})_{\hat i}}{c} -\frac{2}{3}R_{\hat 0\hat j\hat i\hat k} x^{\hat j}x^{\hat k} + O(|\mathbf{x}|^3), \\[4pt]
g_{\hat i\hat j} &= -\delta_{\hat i\hat j} -\frac{1}{3}R_{\hat i\hat k\hat j\hat l} x^{\hat k}x^{\hat l} + O(|\mathbf{x}|^3).
\end{aligned}
\label{eq:general_accelerated_rotating_metric_sec2}
\end{equation}
All curvature components entering the local metric are evaluated
on the observer's worldline at the corresponding proper time and
projected onto the instantaneous comoving tetrad according to
\begin{equation}
R_{\hat a\hat b\hat c\hat d}
=
R_{\mu\nu\rho\sigma}
e_{\hat a}{}^\mu e_{\hat b}{}^\nu
e_{\hat c}{}^\rho e_{\hat d}{}^\sigma.
\label{eq:projected_riemann_sec2}
\end{equation}
The angular velocity \(\boldsymbol{\omega}\) in Eq.~(\ref{eq:general_accelerated_rotating_metric_sec2})
is measured in the same instantaneous comoving frame.

We use the Riemann-tensor convention
\begin{equation}
R^\rho{}_{\sigma\mu\nu} = \partial_\mu\Gamma^\rho_{\nu\sigma} -\partial_\nu\Gamma^\rho_{\mu\sigma} + \Gamma^\rho_{\mu\lambda}\Gamma^\lambda_{\nu\sigma} - \Gamma^\rho_{\nu\lambda}\Gamma^\lambda_{\mu\sigma}.
\label{eq:riemann_convention_sec2}
\end{equation}
The metric above contains the observer’s translational acceleration and spatial rotation, together with the local spacetime curvature. Its limiting cases provide useful consistency checks.

When the background is flat, the Riemann tensor vanishes,
\begin{equation}
R_{\hat a\hat b\hat c\hat d} = 0,
\label{eq:flat_riemann}
\end{equation}
and the metric reduces to the general accelerated-rotating metric in Minkowski spacetime:
\begin{equation}
\begin{aligned}
g_{\hat 0\hat 0} &= \left(1+\frac{a_{\hat i}x^{\hat i}}{c^2}\right)^2 -\frac{\left|\boldsymbol{\omega}\times\mathbf{x}\right|^2}{c^2}, \\
g_{\hat 0\hat i} &= -\frac{(\boldsymbol{\omega}\times\mathbf{x})_{\hat i}}{c}, 
\qquad 
g_{\hat i\hat j} = -\delta_{\hat i\hat j}.
\end{aligned}
\label{eq:flat_accelerated_rotating_metric_sec2}
\end{equation}
This is the flat-spacetime limit of the observer-adapted construction used in our previous approach.

For an observer with no translational acceleration,
\begin{equation}
a_{\hat i} = 0,
\label{eq:zero_acceleration}
\end{equation}
the flat-background metric becomes
\begin{equation}
ds^2 = \left[ 1-\frac{\left|\boldsymbol{\omega}\times\mathbf{x}\right|^2}{c^2} \right](dX^{\hat 0})^2 - 2\frac{(\boldsymbol{\omega}\times\mathbf{x})_{\hat i}}{c}\,dX^{\hat 0}dx^{\hat i} - \delta_{\hat i\hat j}dx^{\hat i}dx^{\hat j}.
\label{eq:pure_rotation_metric}
\end{equation}

This is the rotating-coordinate metric in Cartesian spatial
coordinates. It describes a reference frame whose origin follows
a geodesic worldline, while its spatial axes rotate relative to
Fermi--Walker transport.

For a nonrotating observer,
\begin{equation}
\omega_{\hat i}{}^{\hat j} = 0,
\label{eq:zero_rotation}
\end{equation}
the flat-background metric reduces to
\begin{equation}
ds^2 = \left(1+\frac{a_{\hat i}x^{\hat i}}{c^2}\right)^2 (dX^{\hat 0})^2 - \delta_{\hat i\hat j}dx^{\hat i}dx^{\hat j}.
\label{eq:pure_acceleration_metric}
\end{equation}
For constant acceleration directed along one spatial axis, this is the Rindler metric. Thus, the Rindler metric is recovered as the nonrotating, uniformly accelerated limit of the general construction.

When the spatial tetrad is Fermi--Walker transported,
so that its rotation relative to Fermi--Walker transport
vanishes,
\begin{equation}
\omega_{\hat i}{}^{\hat j} = 0,
\label{eq:fw_transport_limit}
\end{equation}
the metric retains the acceleration and curvature terms but no explicit rotational contributions. In the further limit of a geodesic observer, \(a_{\hat i}=0\), it reduces to the standard Fermi normal-coordinate metric through quadratic order in the spatial distance:
\begin{equation}
\begin{aligned}
g_{\hat 0\hat 0} &= 1 - R_{\hat 0\hat i\hat 0\hat j}x^{\hat i}x^{\hat j} + O(|\mathbf{x}|^3), \\
g_{\hat 0\hat i} &= -\frac{2}{3}R_{\hat 0\hat j\hat i\hat k} x^{\hat j}x^{\hat k} + O(|\mathbf{x}|^3), \\
g_{\hat i\hat j} &= -\delta_{\hat i\hat j} - \frac{1}{3}R_{\hat i\hat k\hat j\hat l} x^{\hat k}x^{\hat l} + O(|\mathbf{x}|^3).
\end{aligned}
\label{eq:fermi_normal_limit}
\end{equation}

These limits establish that the general observer-adapted metric consistently incorporates translational acceleration, spatial rotation, and spacetime curvature. In the following subsections, the curvature tensor will be evaluated for the selected weak-field terrestrial background and projected onto the tetrad of the observer attached to the Earth.

\subsection{Weak-Field Terrestrial Background and Its Curvature}\label{SubSec2.2}

To describe an observer attached to the Earth, we require a background spacetime that incorporates the principal gravitational characteristics of the terrestrial environment. In particular, the model should account for the Earth's mass, its nonspherical mass distribution, and its angular momentum. A suitable starting point is therefore a stationary, axisymmetric, weak-field metric expressed in asymptotically Cartesian coordinates. Unlike the weak-field, slow-rotation Kerr approximation, which describes the exterior gravitational field of an idealized rotating mass with a monopole mass and a spin angular momentum, the terrestrial model adopted here also includes the leading gravitoelectric contribution associated with the Earth's oblateness. Relativistic descriptions of the Earth's gravitational field, including post-Newtonian models that account for its multipolar structure and rotation, have been developed in the context of relativistic geodesy~\cite{Kopeikin2018,Soffel2016}.

We consider coordinates \(x^\mu = (ct, x, y, z)\), with the \(z\)-axis aligned with the Earth's angular momentum \(\mathbf J_E\). Throughout this subsection, \((x,y,z)\) denote Earth-centred Cartesian background coordinates, with the \(z\)-axis aligned with the Earth's angular momentum. These coordinates are used to specify the weak-field terrestrial metric and are distinct from the observer-adapted local spatial coordinates introduced in Section \ref{SubSec2.1}. The latter are constructed from spacelike geodesics orthogonal to the observer's worldline and will be distinguished explicitly in the subsequent application.

The background metric is written as
\begin{equation}
g_{\mu\nu} = \eta_{\mu\nu} + h_{\mu\nu}, 
\qquad 
\eta_{\mu\nu} = \operatorname{diag}(1, -1, -1, -1),
\label{eq:background_metric_perturbation}
\end{equation}
where \(h_{\mu\nu}\) represents a small perturbation of the Minkowski metric. We retain the linear contributions from the terrestrial gravitational field. The resulting metric is
\begin{equation}
\begin{aligned}
g_{00} &= 1 - \frac{2U}{c^2}, \\
g_{0i} &= \frac{4W_i}{c^3}, \\
g_{ij} &= -\left(1+\frac{2U}{c^2}\right)\delta_{ij}.
\end{aligned}
\label{eq:boxed_weak_field_metric}
\end{equation}

Here, \(U\) is the gravitoelectric potential, including the mass monopole and the leading quadrupole contribution, while \(\mathbf W\) is the gravitomagnetic vector potential generated by the Earth's angular momentum.

The gravitoelectric potential is taken to be
\begin{equation}
U(r,\theta) = \frac{GM_E}{r} \left[ 1 - J_2\left(\frac{R_E}{r}\right)^2 P_2(\cos\theta) \right],
\label{eq:gravitoelectric_potential_full}
\end{equation}
where
\begin{equation}
P_2(\cos\theta) = \frac{1}{2}(3\cos^2\theta - 1).
\label{eq:legendre_p2}
\end{equation}
In these expressions, \(G\) is the gravitational constant, \(M_E\) is the Earth's mass, \(R_E\) is its reference equatorial radius, and \(J_2\) is the dimensionless coefficient describing the leading quadrupole deviation from spherical symmetry. The potential can be separated into monopole and quadrupole parts,
\begin{equation}
U = U_M + U_Q,
\label{eq:potential_split}
\end{equation}
with
\begin{equation}
U_M = \frac{GM_E}{r}, 
\qquad 
U_Q = -\frac{GM_EJ_2R_E^2}{r^3}P_2(\cos\theta).
\label{eq:potential_components_sec22}
\end{equation}
Thus, the model retains the dominant spherically symmetric gravitational contribution and the leading correction due to the Earth's oblateness. Higher mass multipoles and time-dependent variations of the terrestrial gravitational field are not included.

The gravitomagnetic vector potential is determined by the Earth's angular momentum:
\begin{equation}
\mathbf W = \frac{G}{2} \frac{\mathbf J_E\times\mathbf x}{r^3},
\label{eq:gravitomagnetic_vector_potential}
\end{equation}
where \(\mathbf x = (x, y, z)\) and \(r = |\mathbf x|\). With \(\mathbf J_E = J_E\hat{\mathbf z}\), its Cartesian components are
\begin{equation}
W_x = -\frac{GJ_Ey}{2r^3}, 
\qquad 
W_y = \frac{GJ_Ex}{2r^3}, 
\qquad 
W_z = 0.
\label{eq:gravitomagnetic_cartesian_components}
\end{equation}
Consequently, the nonzero gravitomagnetic metric components are
\begin{equation}
g_{0x} = -\frac{2GJ_Ey}{c^3r^3}, 
\qquad 
g_{0y} = \frac{2GJ_Ex}{c^3r^3}.
\label{eq:nonzero_gravitomagnetic_metric}
\end{equation}

The normalization of the gravitomagnetic potential in Eq. (\ref{eq:gravitomagnetic_vector_potential}) is fixed by the metric convention in Eq. (\ref{eq:boxed_weak_field_metric}). In particular, it gives
\[
g_{0i}=\frac{2G}{c^3}\frac{(\mathbf J_E\times\mathbf x)_i}{r^3},
\]
or, equivalently, \(g_{0\phi}=2GJ_E\sin^2\theta/(c^3r)\) in spherical coordinates. This is the leading spin-dipole term of the weak-field, slow-rotation Kerr metric in the \( (+---) \) signature with \(x^0=ct\). Thus, the normalization adopted in Eq. (\ref{eq:gravitomagnetic_vector_potential}) is consistent with the corresponding Kerr limit.

The corresponding line element is
\begin{equation}
ds^2 = \left(1 - \frac{2U}{c^2}\right)c^2dt^2 + \frac{8}{c^2}\mathbf W\cdot d\mathbf x\,dt - \left(1+\frac{2U}{c^2}\right)d\mathbf x^2.
\label{eq:weak_field_line_element_sec22}
\end{equation}

The metric \eqref{eq:boxed_weak_field_metric} is a linearized
weak-field model in an asymptotically Cartesian coordinate system
with isotropic spatial coordinates. It retains the gravitoelectric
contributions of the mass monopole and the independent mass
quadrupole, together with the leading gravitomagnetic contribution
of the Earth's spin dipole. The monopole and spin-dipole sectors
correspond to the weak-field, slow-rotation Kerr limit at the
retained order, whereas the mass quadrupole accounts separately
for the Earth's nonspherical mass distribution. The model is not
a complete first post-Newtonian metric: nonlinear gravitational
terms and other post-Newtonian corrections, as well as higher
mass multipoles and time-dependent variations of the terrestrial
field, are neglected.

\subsubsection*{Curvature tensor of the terrestrial background:} The curvature associated with the terrestrial background is calculated from the metric perturbation \(h_{\mu\nu}\). Retaining only terms linear in the perturbation, the Riemann tensor is given by
\[
R_{\alpha\beta\mu\nu} = \frac{1}{2} \left( h_{\alpha\nu,\beta\mu} + h_{\beta\mu,\alpha\nu} - h_{\alpha\mu,\beta\nu} - h_{\beta\nu,\alpha\mu} \right) + O(h^2),
\]
where a comma denotes ordinary partial differentiation with respect to the corresponding Cartesian coordinate. This expression follows the Riemann-tensor convention adopted in Subsection \ref{SubSec2.1} Since the background is stationary, the curvature is determined entirely by spatial derivatives of the gravitational potentials. It can be decomposed into the contributions of the mass monopole, mass quadrupole, and angular momentum:
\[
R_{\alpha\beta\mu\nu} = R_{\alpha\beta\mu\nu}^{(M)} + R_{\alpha\beta\mu\nu}^{(Q)} + R_{\alpha\beta\mu\nu}^{(J)} + O(h^2).
\]

The curvature components entering the observer-adapted metric are obtained by projecting these coordinate components onto the observer's orthonormal tetrad, according to Eq. \(\eqref{eq:projected_riemann_sec2}\). Since the curvature is retained only to first order in the metric perturbation, gravitational corrections to the tetrad are neglected in this projection. However, the zeroth-order Lorentz transformation associated with the observer's motion relative to the asymptotically static frame must be retained. The explicit projection for the Earth-attached observer is carried out in Section  \ref{Sec3}.

\subsubsection*{Construction of the Local Accelerated-Rotating Metric:}
The local metric for an accelerated-rotating observer in the terrestrial background follows from Eq. \(\eqref{eq:general_accelerated_rotating_metric_sec2}\), with the curvature components evaluated to first order in the terrestrial metric perturbation and projected onto the observer's comoving tetrad. Its kinematical contributions are determined by the observer's proper acceleration and the angular velocity of its spatial tetrad relative to Fermi--Walker transport.

Two approximations are involved in this construction. First, the terrestrial gravitational field and its curvature are treated within the linearized weak-field model specified in Subsection \ref{SubSec2.2}. Second, the local metric is expanded in powers of the spatial distance from the observer's worldline and retained through quadratic order. The acceleration and tetrad angular velocity are evaluated consistently within the same first-order weak-field approximation; in particular, products of their first-order gravitational corrections are neglected. Terms cubic and higher order in the local spatial coordinates are also omitted.

These prescriptions define the local metric to be applied to an observer attached to the Earth's rotating surface in Section \ref{Sec3}.

\section{Construction of the Local Metric for an Earth-Attached Observer}
\label{Sec3}
In this section, we apply the general framework developed in Section~\ref{Sec2} to an observer attached to the rotating Earth. The terrestrial gravitational field is modeled by its mass monopole, independent mass quadrupole, and leading gravitomagnetic spin-dipole contributions. We determine the observer's proper acceleration and the angular velocity of its spatial tetrad relative to Fermi--Walker transport, calculate the terrestrial curvature tensor and project it onto the observer's comoving orthonormal tetrad, and combine these quantities to construct the local metric. Throughout this section, the observer is assumed to remain at a fixed spatial position relative to the rotating terrestrial surface. Unless otherwise stated, the calculations are specialized to an equatorial reference event.

\subsection{Worldline, Proper Acceleration, and Comoving Tetrad}\label{SubSec3.1}

We consider an observer attached to the rotating Earth in the stationary, axisymmetric terrestrial gravitational field described in Section \ref{Sec2}. For the description of the Earth-attached observer, it is convenient to express the terrestrial background metric introduced in Section \ref{SubSec2.2} in spherical coordinates \((ct,r,\theta,\phi)\), adapted to its stationary and axisymmetric structure. This is a change of representation of the same background spacetime, not a different gravitational model. Here, \(r\), \(\theta\), and \(\phi\) denote the usual Earth-centred spherical coordinates, with the polar axis aligned with the Earth's angular momentum. In these coordinates, the metric takes the form
\begin{equation}
ds^2 = g_{00}(dx^0)^2 + 2g_{0\phi}dx^0d\phi + g_{rr}dr^2 + g_{\theta\theta}d\theta^2 + g_{\phi\phi}d\phi^2.
\label{eq:axisymmetric_metric_sec31}
\end{equation}

The observer remains at fixed radial and polar coordinates, while its azimuthal coordinate changes with the Earth's angular velocity \(\Omega_E\). Its worldline is therefore given by
\begin{equation}
r = r_0, 
\qquad 
\theta = \theta_0, 
\qquad 
\phi = \phi_0 + \Omega_E t.
\label{eq:earth_observer_worldline_sec31}
\end{equation}

The corresponding coordinate tangent is
\begin{equation}
\frac{dx^\mu}{dt} = (c, 0, 0, \Omega_E).
\label{eq:coordinate_tangent_sec31}
\end{equation}

The four-velocity, normalized according to \(g_{\mu\nu}u^\mu u^\nu = c^2\), is
\begin{equation}
u^\mu = \frac{1}{N}(c, 0, 0, \Omega_E),
\label{eq:four_velocity_sec31}
\end{equation}
where
\begin{equation}
N^2 = g_{00} + 2\frac{\Omega_E}{c}g_{0\phi} + \frac{\Omega_E^2}{c^2}g_{\phi\phi}.
\label{eq:normalization_N_sec31}
\end{equation}
Thus, the proper time of the observer is related to the coordinate time by
\begin{equation}
d\tau = N\,dt.
\label{eq:proper_time_relation_sec31}
\end{equation}

\noindent\textbf{Proper acceleration:} The four-acceleration of the observer is
\begin{equation}
A^\mu = u^\nu\nabla_\nu u^\mu.
\label{eq:four_acceleration_def_sec31}
\end{equation}
For a stationary, axisymmetric metric and a circular worldline with constant angular velocity, its covariant components can be expressed as
\begin{equation}
A_\mu = -\frac{c^2}{2N^2}\partial_\mu \left( g_{00} + 2\frac{\Omega_E}{c}g_{0\phi} + \frac{\Omega_E^2}{c^2}g_{\phi\phi} \right).
\label{eq:covariant_acceleration_sec31}
\end{equation}

We specialize to an equatorial reference event,
\begin{equation}
\theta_0 = \frac{\pi}{2}, 
\qquad 
(r, \theta, \phi) = (r_0, \pi/2, \phi_0).
\label{eq:equatorial_reference_event_sec31}
\end{equation}
By reflection symmetry about the equatorial plane, the polar component of the acceleration vanishes there. Moreover, stationarity and axisymmetry imply that the acceleration has no azimuthal component. Hence, the acceleration is purely radial at the reference event.

We choose the first spatial axis of the comoving tetrad to point radially outward. The signed radial component of the acceleration in this orthonormal frame is then
\begin{equation}
a^{\hat 1} = -\frac{A_r}{\sqrt{-g_{rr}}} = \frac{c^2}{2N^2\sqrt{-g_{rr}}} \left( \partial_r g_{00} + 2\frac{\Omega_E}{c}\partial_r g_{0\phi} + \frac{\Omega_E^2}{c^2}\partial_r g_{\phi\phi} \right)_{r_0,\pi/2}.
\label{eq:radial_acceleration_component_sec31}
\end{equation}
The remaining components vanish:
\begin{equation}
a^{\hat 2} = a^{\hat 3} = 0.
\label{eq:vanishing_acceleration_components_sec31}
\end{equation}

Here, the upper tetrad index denotes the contravariant spatial component. With the outward radial orientation, the acceleration of an observer in circular motion in flat spacetime is directed inward, so its radial component is negative. The invariant proper-acceleration magnitude is \(a = \sqrt{-A_\mu A^\mu} = |a^{\hat 1}|\).

Equation~\eqref{eq:radial_acceleration_component_sec31} is the curved-spacetime counterpart of the acceleration calculation in our previous approach. It determines the acceleration directly from the terrestrial metric and includes the effects of the gravitational field and the observer's rotation. To display the separate contributions, we expand it using the weak-field metric of Section \ref{Sec2}. In particular, we write
\begin{equation}
a^{\hat 1} = a^{\hat 1}_{(0)} + \delta a^{\hat 1}_{(M)} + \delta a^{\hat 1}_{(J_2)} + \delta a^{\hat 1}_{(J)} + \cdots,
\label{eq:acceleration_expansion_sec31}
\end{equation}
where the subscript \((0)\) denotes the flat-background contribution for the same circular worldline, while \(M\), \(J_2\), and \(J\) denote the contributions associated with the terrestrial mass monopole, mass quadrupole, and spin, respectively. In the flat-background limit, \(g_{00} = 1\), \(g_{0\phi} = 0\), \(g_{rr} = -1\), and \(g_{\phi\phi} = -r^2\). Consequently,
\begin{equation}
N^2 = 1 - \frac{\Omega_E^2r_0^2}{c^2}, 
\qquad 
\gamma = \frac{1}{N},
\label{eq:flat_limit_N_gamma}
\end{equation}
and Eq.~\eqref{eq:radial_acceleration_component_sec31} reduces to
\begin{equation}
a^{\hat 1}_{(0)} = -\gamma^2r_0\Omega_E^2.
\label{eq:flat_background_acceleration}
\end{equation}
This is the flat-background acceleration of an observer following the same circular trajectory, and provides the appropriate reference for identifying the gravitational corrections.

The gravitational corrections in Eq. (\ref{eq:acceleration_expansion_sec31}) follow by expanding Eq. (\ref{eq:radial_acceleration_component_sec31}) to first order in the terrestrial metric perturbation. At the equatorial reference event, the monopole and quadrupole potentials are \(U_M=GM_E/r_0\) and \(U_Q=GM_EJ_2R_E^2/(2r_0^3)\), respectively. Using \(\beta_0=\Omega_Er_0/c\) and \(\gamma_0=(1-\beta_0^2)^{-1/2}\), we obtain
\begin{equation}
\begin{aligned}
\delta a_{\hat1}^{(M)}
&=\frac{GM_E}{r_0^2}\gamma_0^2
\left[1+\beta_0^2-\gamma_0^2\beta_0^2(3+\beta_0^2)\right],\\
\delta a_{\hat1}^{(J_2)}
&=\frac{GM_EJ_2R_E^2}{2r_0^4}\gamma_0^2
\left[3(1+\beta_0^2)-\gamma_0^2\beta_0^2(3+\beta_0^2)\right],\\
\delta a_{\hat1}^{(J)}
&=\frac{2GJ_E\Omega_E}{c^2r_0^2}\gamma_0^2
\left[-1+2\gamma_0^2\beta_0^2\right].
\end{aligned}
\label{eq:acceleration_weak_field_expansion}
\end{equation}
Here, the three terms represent the contributions of the mass monopole, the independent mass quadrupole, and the spin-dipole field, respectively. These expressions, together with the flat-background result (\ref{eq:flat_background_acceleration}), determine the signed radial proper acceleration within the retained first-order terrestrial model.

\noindent\textbf{Comoving tetrad:} To express the observer's acceleration and rotation in its instantaneous rest frame, we construct an orthonormal tetrad adapted to its four-velocity. We first introduce a local static orthonormal frame. Its timelike and azimuthal basis vectors are
\begin{equation}
e_{(0)} = \frac{1}{\sqrt{g_{00}}}\partial_0,
\label{eq:static_frame_0_sec31}
\end{equation}
\begin{equation}
e_{(2)} = \frac{1}{\sqrt{-g_{\phi\phi}+g_{0\phi}^2/g_{00}}} \left( \partial_\phi - \frac{g_{0\phi}}{g_{00}}\partial_0 \right).
\label{eq:static_frame_2_sec31}
\end{equation}
The radial and northward basis vectors are chosen as
\begin{equation}
e_{(1)} = \frac{1}{\sqrt{-g_{rr}}}\partial_r, 
\qquad 
e_{(3)} = -\frac{1}{\sqrt{-g_{\theta\theta}}}\partial_\theta.
\label{eq:static_frame_13_sec31}
\end{equation}

The Earth-attached observer moves azimuthally relative to this local static frame. Its four-velocity can therefore be expressed as
\begin{equation}
\frac{u}{c} = \gamma\left(e_{(0)} + \beta e_{(2)}\right), 
\qquad 
\gamma = \frac{1}{\sqrt{1-\beta^2}},
\label{eq:four_velocity_boost_sec31}
\end{equation}
where \(\beta\) is the azimuthal velocity measured by the local static observer in units of \(c\). Comparing this expression with Eq.~\eqref{eq:four_velocity_sec31}, we obtain
\begin{equation}
\beta = \frac{\dfrac{\Omega_E}{c} \sqrt{-g_{\phi\phi}+g_{0\phi}^2/g_{00}}}{\sqrt{g_{00}}+\dfrac{\Omega_E}{c}\dfrac{g_{0\phi}}{\sqrt{g_{00}}}}
\label{eq:azimuthal_velocity_beta_sec31}
\end{equation}
at the observer's position. The corresponding Lorentz factor is determined by Eq.~\eqref{eq:four_velocity_boost_sec31}.

The comoving tetrad is obtained by a Lorentz boost in the azimuthal direction:
\begin{equation}
e_{\hat 0} = \gamma(e_{(0)} + \beta e_{(2)}),
\label{eq:comoving_0_sec31}
\end{equation}
\begin{equation}
e_{\hat 2} = \gamma(\beta e_{(0)} + e_{(2)}),
\label{eq:comoving_2_sec31}
\end{equation}
\begin{equation}
e_{\hat 1} = e_{(1)}, 
\qquad 
e_{\hat 3} = e_{(3)}.
\label{eq:comoving_13_sec31}
\end{equation}
In particular, \(e_{\hat 0} = u/c\), while the spatial axes point in the radial, eastward, and northward directions, respectively. This tetrad is orthonormal and adapted to the observer's instantaneous rest frame.

\noindent\textbf{Angular velocity of the comoving tetrad:} The angular velocity entering the local metric is the rotation of the observer's spatial tetrad relative to Fermi–Walker transport. It must therefore be calculated from the covariant evolution of the spatial basis vectors, rather than identified directly with the coordinate angular velocity \(\Omega_E\).

Following the transport prescription of Section \ref{Sec2}, we write
\begin{equation}
\frac{D e_{\hat i}{}^\mu}{d\tau} = \frac{u^\mu}{c^2}a_{\hat i} + \omega_{\hat i}{}^{\hat j}e_{\hat j}{}^\mu,
\label{eq:transport_equation_sec31}
\end{equation}
where \(a_{\hat i}\) denotes the contravariant spatial tetrad components of the four-acceleration and \(\omega_{\hat i\hat j} = -\omega_{\hat j\hat i}\). For the equatorial observer, the radial and eastward axes rotate in their common plane, so the rotation vector has only a northward component. With the orientation convention in which positive rotation is from the radial axis toward the eastward axis, we define
\begin{equation}
\omega_{\hat 3} = \omega_{\hat 1}{}^{\hat 2}.
\label{eq:omega_3_definition}
\end{equation}
The transport equation gives the following explicit expression:
\begin{equation}
\omega_{\hat 3} = -e_{\hat 2\mu}u^\nu \left( \partial_\nu e_{\hat 1}{}^\mu + \Gamma^\mu_{\nu\lambda}e_{\hat 1}{}^\lambda \right).
\label{eq:omega_3_explicit}
\end{equation}
For the stationary, axisymmetric tetrad in Eqs.~\eqref{eq:comoving_0_sec31}--\eqref{eq:comoving_13_sec31}, the components of \(e_{\hat 1}{}^\mu\) are independent of \(t\) and \(\phi\). Thus, Eq.~\eqref{eq:omega_3_explicit} can also be written as
\begin{equation}
\omega_{\hat 3} = -\frac{1}{\sqrt{-g_{rr}}} e_{\hat 2\mu}u^\nu \Gamma^\mu_{\nu r}.
\label{eq:omega_3_christoffel}
\end{equation}
Here, \(u^\nu\), \(e_{\hat 2\mu}\), and the Christoffel symbols are evaluated at the reference event. Equations~\eqref{eq:azimuthal_velocity_beta_sec31}, \eqref{eq:comoving_2_sec31}, and \eqref{eq:omega_3_christoffel} determine the comoving angular velocity in terms of the terrestrial metric, its connection coefficients, and the Earth's angular velocity \(\Omega_E\).

As with the acceleration, we distinguish the flat-background contribution from the gravitational corrections:
\begin{equation}
\omega_{\hat 3} = \omega_{\hat 3}^{(0)} + \delta\omega_{\hat 3}^{(M)} + \delta\omega_{\hat 3}^{(J_2)} + \delta\omega_{\hat 3}^{(J)} + \cdots.
\label{eq:omega_expansion_sec31}
\end{equation}
In the flat-background limit, the tetrad becomes the usual comoving tetrad of an observer moving on a circle of radius \(r_0\) with angular velocity \(\Omega_E\). Evaluation of Eq.~\eqref{eq:omega_3_christoffel} then gives
\begin{equation}
\omega_{\hat 3}^{(0)} = \gamma^2\Omega_E.
\label{eq:flat_background_omega}
\end{equation}
This result includes the relativistic effect associated with the rotation of the comoving frame and is the appropriate flat-background limit for the present circular worldline. To obtain the gravitational corrections in Eq. (\ref{eq:omega_expansion_sec31}), we evaluate Eq. (\ref{eq:omega_3_christoffel}) using the weak-field metric and the comoving tetrad of Eqs. (\ref{eq:four_velocity_boost_sec31})–(\ref{eq:comoving_13_sec31}), retaining terms only to first order in the terrestrial perturbation. With \(\beta_0=\Omega_Er_0/c\) and \(\gamma_0=(1-\beta_0^2)^{-1/2}\), the resulting contributions are
\begin{equation}
\begin{aligned}
\delta\omega_{\hat3}^{(M)}
&=\gamma_0^2\Omega_E\frac{GM_E}{c^2r_0}
\left[-1+4\gamma_0^2\beta_0^2\right],\\
\delta\omega_{\hat3}^{(J_2)}
&=\gamma_0^2\Omega_E\frac{GM_EJ_2R_E^2}{2c^2r_0^3}
\left[-5+4\gamma_0^2\beta_0^2\right],\\
\delta\omega_{\hat3}^{(J)}
&=\gamma_0^4\frac{GJ_E}{c^2r_0^3}
(1+\beta_0^2)(1-3\beta_0^2).
\end{aligned}
\label{eq:angular_velocity_weak_field_expansion}
\end{equation}
The first two terms arise from the gravitoelectric monopole and quadrupole potentials, while the last term is generated by the gravitomagnetic spin-dipole contribution. Together with Eq. (\ref{eq:flat_background_omega}), these expressions determine the angular velocity of the comoving spatial tetrad relative to Fermi–Walker transport within the adopted first-order approximation.

Equations~\eqref{eq:radial_acceleration_component_sec31} and \eqref{eq:omega_3_christoffel}, together with the explicit first-order expansions derived above, determine the two kinematical quantities required for constructing the local metric: the proper acceleration and the angular velocity of the comoving spatial frame relative to Fermi–Walker transport. Both quantities are expressed in the observer’s local orthonormal frame and include separately identifiable contributions from the terrestrial mass monopole, mass quadrupole, and spin. They will be combined with the projected curvature components in Subsection \ref{SubSec3.3}.

\subsection{Terrestrial Curvature and Its Projection onto the Comoving Tetrad}\label{SubSec3.2}

Having determined the proper acceleration and comoving tetrad of the Earth-attached observer in Subsection~\ref{SubSec3.1}, we now calculate the terrestrial curvature components entering the local metric. We first evaluate the linearized Riemann tensor generated by the Earth's mass monopole, mass quadrupole, and angular momentum at the equatorial reference event. We then transform these components into the observer's comoving orthonormal frame. The resulting projected components provide the curvature quantities required in Subsection~\ref{SubSec3.3}.

We adopt the Riemann tensor convention specified in Section~\ref{Sec2}:
\begin{equation}
R^\rho{}_{\sigma\mu\nu}
=
\partial_\mu\Gamma^\rho_{\nu\sigma}
-\partial_\nu\Gamma^\rho_{\mu\sigma}
+\Gamma^\rho_{\mu\lambda}\Gamma^\lambda_{\nu\sigma}
-\Gamma^\rho_{\nu\lambda}\Gamma^\lambda_{\mu\sigma}.
\label{eq:riemann_convention_sec32}
\end{equation}

To evaluate the background curvature at the equatorial reference event, we introduce an Earth-centred Cartesian coordinate system \((X,Y,Z)\), obtained from the background Cartesian coordinates \((x,y,z)\) of Section \ref{SubSec2.2} by a constant spatial rotation about the Earth's symmetry axis. The axes are chosen such that, at the reference event, the \(X\)-, \(Y\)-, and \(Z\)-directions coincide with the local radial, eastward, and northward directions, respectively. Accordingly, the reference event is located at \((X,Y,Z)=(r_0,0,0)\). This orientation is adopted to simplify the evaluation of the curvature components and to facilitate their subsequent projection onto the observer's orthonormal tetrad.

\noindent\textbf{Coordinate components of the terrestrial curvature:}
The gravitoelectric potential is decomposed into its monopole and quadrupole contributions:
\begin{equation}
U=U_M+U_Q,
\label{eq:potential_decomposition_sec32}
\end{equation}
where
\begin{equation}
U_M=\frac{GM_E}{r},
\qquad
U_Q=-\frac{GM_EJ_2R_E^2}{r^3}P_2(\cos\theta),
\label{eq:monopole_quadrupole_potential_sec32}
\end{equation}
with
\begin{equation}
P_2(\cos\theta)=\frac{1}{2}(3\cos^2\theta-1).
\label{eq:second_legendre_polynomial_sec32}
\end{equation}

The gravitomagnetic vector potential is
\begin{equation}
\mathbf W=\frac{G}{2}\frac{\mathbf J_E\times\mathbf x}{r^3},
\label{eq:gravitomagnetic_vector_potential_sec32}
\end{equation}
where \(\mathbf J_E=J_E\hat{\mathbf z}\). Its Cartesian components are
\begin{equation}
W_X=-\frac{GJ_EY}{2r^3},
\qquad
W_Y=\frac{GJ_EX}{2r^3},
\qquad
W_Z=0.
\label{eq:gravitomagnetic_potential_components_sec32}
\end{equation}

For the stationary weak-field metric of Section~\ref{Sec2}, the linearized temporal-spatial curvature components are
\begin{equation}
R_{0i0j}=\frac{1}{c^2}U_{,ij},
\label{eq:temporal_spatial_curvature_sec32}
\end{equation}
where a comma denotes differentiation with respect to the Cartesian spatial coordinates. We introduce the curvature scales
\begin{equation}
m_0=\frac{GM_E}{c^2r_0^3},
\qquad
q_0=\frac{GM_EJ_2R_E^2}{c^2r_0^5}.
\label{eq:monopole_quadrupole_curvature_scales_sec32}
\end{equation}

At the equatorial reference event, the Hessian of the gravitational potential is diagonal:
\begin{equation}
\left.U_{,ij}\right|_0
=
\begin{pmatrix}
\dfrac{2GM_E}{r_0^3}
+\dfrac{6GM_EJ_2R_E^2}{r_0^5}
&0&0\\[8pt]
0&
-\dfrac{GM_E}{r_0^3}
-\dfrac{3GM_EJ_2R_E^2}{2r_0^5}
&0\\[8pt]
0&0&
-\dfrac{GM_E}{r_0^3}
-\dfrac{9GM_EJ_2R_E^2}{2r_0^5}
\end{pmatrix}.
\label{eq:potential_hessian_sec32}
\end{equation}

It follows that the independent nonzero temporal-spatial curvature components are
\begin{equation}
R_{0101}=2m_0+6q_0,
\label{eq:R0101_sec32}
\end{equation}
\begin{equation}
R_{0202}=-m_0-\frac{3}{2}q_0,
\label{eq:R0202_sec32}
\end{equation}
\begin{equation}
R_{0303}=-m_0-\frac{9}{2}q_0.
\label{eq:R0303_sec32}
\end{equation}
These components satisfy
\begin{equation}
R_{0101}+R_{0202}+R_{0303}=0,
\label{eq:temporal_spatial_trace_sec32}
\end{equation}
as expected for the vacuum exterior field at the retained linearized order.

The purely spatial components follow from the linearized Riemann tensor and the spatial metric perturbation \(h_{ij}=-2U\delta_{ij}/c^2\):
\begin{equation}
R_{ijkl}
=
-\frac{1}{c^2}
\left(
\delta_{il}U_{,jk}
+\delta_{jk}U_{,il}
-\delta_{ik}U_{,jl}
-\delta_{jl}U_{,ik}
\right).
\label{eq:spatial_curvature_sec32}
\end{equation}

At the reference event, the independent nonzero components are
\begin{equation}
R_{1212}=m_0+\frac{9}{2}q_0,
\label{eq:R1212_sec32}
\end{equation}
\begin{equation}
R_{1313}=m_0+\frac{3}{2}q_0,
\label{eq:R1313_sec32}
\end{equation}
\begin{equation}
R_{2323}=-2m_0-6q_0.
\label{eq:R2323_sec32}
\end{equation}

Equations~\eqref{eq:R0101_sec32}--\eqref{eq:R2323_sec32} describe the gravitoelectric curvature associated with the mass monopole and quadrupole.

The spin contribution arises from the off-diagonal metric components \(g_{0i}=4W_i/c^3\). For a stationary metric, the corresponding mixed curvature components are
\begin{equation}
R_{0ijk}
=
\frac{1}{2}\left(h_{0k,ij}-h_{0j,ik}\right)
=
\frac{2}{c^3}\left(W_{k,ij}-W_{j,ik}\right).
\label{eq:mixed_gravitomagnetic_curvature_sec32}
\end{equation}

Using Eq.~\eqref{eq:gravitomagnetic_potential_components_sec32}, and defining
\begin{equation}
s_0=\frac{3GJ_E}{c^3r_0^4},
\label{eq:spin_curvature_scale_sec32}
\end{equation}
we obtain, at the equatorial reference event,
\begin{equation}
R_{0112}=s_0,
\qquad
R_{0323}=s_0.
\label{eq:independent_spin_curvature_components_sec32}
\end{equation}

All other components of this type follow from the algebraic symmetries of the Riemann tensor:
\begin{equation}
R_{\alpha\beta\mu\nu}
=
-R_{\beta\alpha\mu\nu}
=
-R_{\alpha\beta\nu\mu}
=
R_{\mu\nu\alpha\beta}.
\label{eq:riemann_symmetries_sec32}
\end{equation}

Thus, Eqs.~\eqref{eq:R0101_sec32}--\eqref{eq:independent_spin_curvature_components_sec32} give the independent nonzero components of the terrestrial Riemann tensor at the reference event within the retained weak-field approximation.

\noindent\textbf{Projection onto the comoving tetrad:}
The curvature components entering the observer's local metric must be expressed in the comoving orthonormal frame constructed in Subsection~3.1. We therefore use
\begin{equation}
R_{\hat a\hat b\hat c\hat d}
=
R_{\mu\nu\rho\sigma}
e_{\hat a}{}^\mu
e_{\hat b}{}^\nu
e_{\hat c}{}^\rho
e_{\hat d}{}^\sigma.
\label{eq:curvature_tetrad_projection_sec32}
\end{equation}

At linear order in the gravitational perturbation, the curvature components calculated in Cartesian coordinates can be identified with those in the local static orthonormal frame. Corrections arising from the gravitational normalization of the static tetrad would multiply the first-order curvature and hence contribute only at second order in the weak-field perturbation.

The transformation from the local static frame to the observer's comoving frame is a Lorentz boost in the eastward direction. Its matrix is
\begin{equation}
\Lambda_{\hat a}{}^A
=
\begin{pmatrix}
\gamma&0&\gamma\beta&0\\
0&1&0&0\\
\gamma\beta&0&\gamma&0\\
0&0&0&1
\end{pmatrix},
\label{eq:eastward_boost_matrix_sec32}
\end{equation}
where \(\beta\) and \(\gamma\) are given by Eqs.~(\ref{eq:four_velocity_boost_sec31}) and (\ref{eq:azimuthal_velocity_beta_sec31}). 

Since the curvature components are retained only to first order in the terrestrial metric perturbation, the Lorentz transformation used in their projection must be evaluated at zeroth order in that perturbation. Accordingly, throughout the curvature projection, we use
\[
\beta=\beta_0=\frac{\Omega_E r_0}{c},
\qquad
\gamma=\gamma_0=(1-\beta_0^2)^{-1/2}.
\]
Gravitational corrections to these boost parameters would multiply the first-order curvature components and therefore contribute only at second order in the metric perturbation, which is beyond the accuracy considered here.

Consequently,
\begin{equation}
R_{\hat a\hat b\hat c\hat d}
=
\Lambda_{\hat a}{}^A
\Lambda_{\hat b}{}^B
\Lambda_{\hat c}{}^C
\Lambda_{\hat d}{}^D
R_{ABCD}.
\label{eq:boosted_curvature_sec32}
\end{equation}

Carrying out this transformation, the independent nonzero components in the comoving frame are
\begin{equation}
R_{\hat0\hat1\hat0\hat1}
=
\gamma^2
\left[
(2+\beta^2)m_0
+\left(6+\frac{9}{2}\beta^2\right)q_0
-2\beta s_0
\right].
\label{eq:boosted_R0101_sec32}
\end{equation}

\begin{equation}
R_{\hat0\hat1\hat1\hat2}
=
\gamma^2
\left[
(1+\beta^2)s_0
-\beta\left(3m_0+\frac{21}{2}q_0\right)
\right].
\label{eq:boosted_R0112_sec32}
\end{equation}

\begin{equation}
R_{\hat0\hat2\hat0\hat2}
=
-m_0-\frac{3}{2}q_0.
\label{eq:boosted_R0202_sec32}
\end{equation}

\begin{equation}
R_{\hat0\hat3\hat0\hat3}
=
-\gamma^2
\left[
(1+2\beta^2)m_0
+\left(\frac{9}{2}+6\beta^2\right)q_0
-2\beta s_0
\right].
\label{eq:boosted_R0303_sec32}
\end{equation}

\begin{equation}
R_{\hat0\hat3\hat2\hat3}
=
\gamma^2
\left[
(1+\beta^2)s_0
-\beta\left(3m_0+\frac{21}{2}q_0\right)
\right].
\label{eq:boosted_R0323_sec32}
\end{equation}

\begin{equation}
R_{\hat1\hat2\hat1\hat2}
=
\gamma^2
\left[
(1+2\beta^2)m_0
+\left(\frac{9}{2}+6\beta^2\right)q_0
-2\beta s_0
\right].
\label{eq:boosted_R1212_sec32}
\end{equation}

\begin{equation}
R_{\hat1\hat3\hat1\hat3}
=
m_0+\frac{3}{2}q_0.
\label{eq:boosted_R1313_sec32}
\end{equation}

\begin{equation}
R_{\hat2\hat3\hat2\hat3}
=
-\gamma^2
\left[
(2+\beta^2)m_0
+\left(6+\frac{9}{2}\beta^2\right)q_0
-2\beta s_0
\right].
\label{eq:boosted_R2323_sec32}
\end{equation}

All other components are obtained from these expressions using the Riemann tensor symmetries in Eq.~\eqref{eq:riemann_symmetries_sec32}.

Additional details of the Cartesian differentiation and
the Lorentz projection, including representative derivations
of the velocity-dependent curvature terms, are provided in
~\ref{App:curvature_projection}.

These results show explicitly how the observer's azimuthal
motion modifies the curvature components measured in its
comoving frame. The Lorentz boost mixes the temporal-spatial,
purely spatial, and mixed components of the curvature tensor.
Consequently, the projected components contain contributions
from both the gravitoelectric field generated by the Earth's
mass distribution and the gravitomagnetic field associated
with its angular momentum. In particular, the mixed components
in Eqs.~\eqref{eq:boosted_R0112_sec32} and
\eqref{eq:boosted_R0323_sec32} contain the direct spin
contribution as well as terms proportional to the observer's
velocity multiplied by the monopole and quadrupole curvature
scales. Similarly, the spin contribution enters the measured
temporal-spatial and purely spatial curvature components
through the Lorentz boost.

As a consistency check, in the limit \(\beta\rightarrow 0\), the projected components reduce to the corresponding local static-frame curvature components. In the flat-background limit, \(m_0,q_0,s_0\rightarrow 0\), all projected curvature components vanish, as required. The projected curvature components in
Eqs.~\eqref{eq:boosted_R0101_sec32}--\eqref{eq:boosted_R2323_sec32},
together with the proper acceleration and tetrad angular
velocity determined in Subsection~\ref{SubSec3.1}, provide the curvature
and kinematical quantities required to construct the local
metric at the equatorial reference event in Subsection~\ref{SubSec3.3},
within the adopted weak-field approximation.

\subsection{The Local Metric of the Earth-Attached Observer}
\label{SubSec3.3}

We now construct the local metric associated with the Earth-attached observer by substituting the kinematical and curvature quantities obtained in the preceding subsections into the general accelerated-rotating metric derived in Section~\ref{Sec2}. The construction is performed at the equatorial reference event and retains terms through quadratic order in the observer's local spatial coordinates. The terrestrial curvature is treated within the linearized weak-field approximation adopted in Subsection~\ref{SubSec3.2}.

To distinguish the observer-adapted coordinates from the Earth-centred background Cartesian coordinates introduced in Subsection~\ref{SubSec2.2} and the rotated Cartesian coordinates used for the curvature evaluation in Subsection~\ref{SubSec3.2}, we denote the local spatial coordinates by
\[
(\xi,\eta,\zeta)
=(X^{\hat 1},X^{\hat 2},X^{\hat 3}),
\]
with positive directions corresponding to the outward radial, eastward, and northward directions, respectively. Their origin lies on the observer's worldline at the reference event, and the corresponding time coordinate is \(X^{\hat 0}=c\tau\).

At the equatorial reference event, the proper acceleration has only a radial component, \(a^{\hat 1}\), while the angular velocity of the comoving spatial tetrad has only a northward component, \(\omega_{\hat 3}\). With the orientation convention of Subsection~\ref{SubSec3.1}, the rotation vector is therefore
\[
\boldsymbol{\omega}=(0,0,\omega_{\hat 3}),
\]
and its action on the local spatial coordinates is
\[
\boldsymbol{\omega}\times\boldsymbol{\xi}
=
(-\omega_{\hat 3}\eta,\,
  \omega_{\hat 3}\xi,\,
  0).
\]

For compactness, we introduce the following notation for the
independent curvature components obtained in
Eqs.~(\ref{eq:boosted_R0101_sec32})--(\ref{eq:boosted_R2323_sec32}):
\begin{align}
\mathcal{E}_1
&\equiv R_{\hat0\hat1\hat0\hat1} ,
\\
\mathcal{E}_2
&\equiv R_{\hat0\hat2\hat0\hat2},
\\
\mathcal{E}_3
&\equiv R_{\hat0\hat3\hat0\hat3},
\\
\mathcal{K}_{12}
&\equiv R_{\hat1\hat2\hat1\hat2},
\\
\mathcal{K}_{13}
&\equiv R_{\hat1\hat3\hat1\hat3},
\\
\mathcal{K}_{23}
&\equiv R_{\hat2\hat3\hat2\hat3},
\\
\mathcal{C}
&\equiv R_{\hat0\hat1\hat1\hat2}
 =R_{\hat0\hat3\hat2\hat3}.
\end{align}
Their explicit expressions are
\begin{align}
\mathcal{E}_1
&=
\gamma^2
\left[
(2+\beta^2)m_0
+\left(6+\frac{9}{2}\beta^2\right)q_0
-2\beta s_0
\right],
\label{eq:E1_curvature_coefficient}
\\
\mathcal{E}_2
&=-m_0-\frac{3}{2}q_0,
\label{eq:E2_curvature_coefficient}
\\
\mathcal{E}_3
&=
-\gamma^2
\left[
(1+2\beta^2)m_0
+\left(\frac{9}{2}+6\beta^2\right)q_0
-2\beta s_0
\right],
\label{eq:E3_curvature_coefficient}
\\
\mathcal{K}_{12}
&=
\gamma^2
\left[
(1+2\beta^2)m_0
+\left(\frac{9}{2}+6\beta^2\right)q_0
-2\beta s_0
\right],
\label{eq:K12_curvature_coefficient}
\\
\mathcal{K}_{13}
&=m_0+\frac{3}{2}q_0,
\label{eq:K13_curvature_coefficient}
\\
\mathcal{K}_{23}
&=
-\gamma^2
\left[
(2+\beta^2)m_0
+\left(6+\frac{9}{2}\beta^2\right)q_0
-2\beta s_0
\right],
\label{eq:K23_curvature_coefficient}
\\
\mathcal{C}
&=
\gamma^2
\left[
(1+\beta^2)s_0
-\beta\left(3m_0+\frac{21}{2}q_0\right)
\right].
\label{eq:C_curvature_coefficient}
\end{align}
Here, \(m_0\), \(q_0\), and \(s_0\) are the curvature scales
defined in Eqs.~(\ref{eq:monopole_quadrupole_curvature_scales_sec32}) and (\ref{eq:spin_curvature_scale_sec32}). Since the curvature
components have been calculated to first order in the
terrestrial gravitational perturbation, the boost parameters
appearing in Eqs.~\eqref{eq:E1_curvature_coefficient}--
\eqref{eq:C_curvature_coefficient} are understood to be
evaluated consistently at zeroth order in that perturbation.
Thus, within these curvature coefficients,
\[
\beta=\beta_0=\frac{\Omega_Er_0}{c},
\qquad
\gamma=\gamma_0=
\frac{1}{\sqrt{1-\beta_0^2}}.
\]
This prescription excludes products of the gravitational
corrections to the boost parameters with the first-order
curvature, which would lie beyond the retained weak-field
order. The acceleration \(a_{\hat1}\) and tetrad angular velocity \(\omega_{\hat3}\) are obtained by adding their flat-background contributions, Eqs. (\ref{eq:flat_background_acceleration}) and (\ref{eq:flat_background_omega}), to the explicit first-order terrestrial corrections derived in Subsection \ref{SubSec3.1}. The boost parameters in these curvature coefficients are evaluated at zeroth order in the gravitational perturbation, whereas the acceleration and angular velocity include their respective first-order gravitational corrections. Products of first-order gravitational corrections are consistently neglected.

\noindent\textbf{Metric components:}
Substitution of these quantities into the general
accelerated-rotating metric of Section~\ref{Sec2} gives the temporal
component
\begin{align}
g_{\hat0\hat0}
={}&
\left(1+\frac{a^{\hat1}\xi}{c^2}\right)^2
-\frac{\omega_{\hat3}^2}{c^2}(\xi^2+\eta^2)
\nonumber\\
&-\mathcal{E}_1\xi^2
-\mathcal{E}_2\eta^2
-\mathcal{E}_3\zeta^2
+O(|\boldsymbol{\xi}|^3).
\label{eq:earth_local_g00}
\end{align}
The temporal-spatial components are
\begin{align}
g_{\hat0\hat1}
&=
\frac{\omega_{\hat3}}{c}\eta
-\frac{2}{3}\mathcal{C}\xi \eta
+O(|\boldsymbol{\xi}|^3),
\label{eq:earth_local_g01}
\\
g_{\hat0\hat2}
&=
-\frac{\omega_{\hat3}}{c}\xi
+\frac{2}{3}\mathcal{C}(\xi^2-\zeta^2)
+O(|\boldsymbol{\xi}|^3),
\label{eq:earth_local_g02}
\\
g_{\hat0\hat3}
&=
\frac{2}{3}\mathcal{C}\eta \zeta
+O(|\boldsymbol{\xi}|^3).
\label{eq:earth_local_g03}
\end{align}
The spatial components are
\begin{align}
g_{\hat1\hat1}
&=
-1-\frac{1}{3}
\left(\mathcal{K}_{12}\eta^2+
      \mathcal{K}_{13}\zeta^2\right)
+O(|\boldsymbol{\xi}|^3),
\label{eq:earth_local_g11}
\\
g_{\hat2\hat2}
&=
-1-\frac{1}{3}
\left(\mathcal{K}_{12}\xi^2+
      \mathcal{K}_{23}\zeta^2\right)
+O(|\boldsymbol{\xi}|^3),
\label{eq:earth_local_g22}
\\
g_{\hat3\hat3}
&=
-1-\frac{1}{3}
\left(\mathcal{K}_{13}\xi^2+
      \mathcal{K}_{23}\eta^2\right)
+O(|\boldsymbol{\xi}|^3),
\label{eq:earth_local_g33}
\end{align}
where the off-diagonal spatial components vanish through
quadratic order:
\begin{equation}
g_{\hat1\hat2}
=g_{\hat1\hat3}
=g_{\hat2\hat3}
=O(|\boldsymbol{\xi}|^3).
\label{eq:earth_local_gij_offdiagonal}
\end{equation}

In the above expressions, the proper acceleration
\(a^{\hat 1}\) and the tetrad angular velocity
\(\omega_{\hat 3}\) are determined from the terrestrial
metric as specified in Subsection~\ref{SubSec3.1}. Since the
gravitational field is treated to first order, all
kinematical terms involving these quantities are
understood to be expanded consistently to the same
order, with products of first-order gravitational
corrections discarded. Thus, the compact squared
expressions in the metric components do not imply
retention of terms beyond the adopted linearized
weak-field approximation.

The resulting line element can consequently be written as
\begin{align}
ds^2={}&
g_{\hat0\hat0}(cd\tau)^2
+2g_{\hat0\hat1}\,cd\tau\,d\xi
+2g_{\hat0\hat2}\,cd\tau\,d\eta
+2g_{\hat0\hat3}\,cd\tau\,d\zeta
\nonumber\\
&+g_{\hat1\hat1}d\xi^2
+g_{\hat2\hat2}d\eta^2
+g_{\hat3\hat3}d\zeta^2,
\label{eq:earth_attached_local_line_element}
\end{align}
with the metric components given by
Eqs.~\eqref{eq:earth_local_g00}--
\eqref{eq:earth_local_gij_offdiagonal}.

This form displays separately the contributions associated
with the observer's acceleration, the rotation of its
comoving spatial frame, and the curvature of the terrestrial
gravitational field. The acceleration enters the temporal
component through the factor
\((1+a^{\hat1}\xi/c^2)^2\), while the tetrad rotation generates
the terms linear in the local spatial coordinates in
\(g_{\hat0\hat1}\) and \(g_{\hat0\hat2}\), as well as its
quadratic contribution to \(g_{\hat0\hat0}\). The remaining
quadratic terms are determined by the projected Riemann
tensor. In particular, the coefficient \(\mathcal{C}\)
produces curvature-dependent contributions to the
temporal-spatial components, reflecting the mixing of
gravitoelectric and gravitomagnetic curvature in the
observer's comoving frame.

The metric obtained above is the local
accelerated-rotating metric of an observer fixed to the
rotating Earth, specialized to an equatorial reference event
and expressed in the observer's orthonormal frame. It
incorporates the terrestrial mass monopole, independent mass
quadrupole, and leading spin-dipole contributions within the
adopted weak-field model. Its local-coordinate expansion is
retained through quadratic order in spatial distance, while
the curvature is evaluated to first order in the terrestrial
gravitational perturbation. The acceleration and tetrad
rotation are specified by the corresponding expressions in
Subsection~\ref{SubSec3.1}.

In the following section, we examine the consistency of this
construction through its limiting cases, estimate the
relative magnitudes of the terrestrial contributions, and
discuss its physical interpretation and possible applications.
We also specify the approximation scheme and the domain
within which the resulting local metric is applicable.

\section{Limiting Cases, Terrestrial Scales, and Physical Implications}\label{Sec4}

The local metric derived in Section~\ref{Sec3} incorporates the kinematic effects associated with the acceleration and rotation of an Earth-attached observer, together with the curvature generated by Earth's mass distribution and angular momentum. In this section, we examine the consistency of the construction through appropriate limiting cases, estimate the characteristic magnitudes of the retained terrestrial contributions, and discuss possible applications of the resulting metric. We also specify the approximation scheme and the domain within which the local description is applicable.

\subsection{Limiting Cases and Consistency Checks}

The first consistency check concerns the recovery of the accelerated-rotating observer metric in Minkowski spacetime. When the terrestrial gravitational field is removed, the curvature coefficients introduced in Section~3.3 vanish:
\begin{equation}
\mathcal{E}_i = \mathcal{K}_{ij} = \mathcal{C} = 0.
\label{eq:limit_vanishing_curvature_sec41}
\end{equation}
The local metric consequently reduces to
\begin{equation}
\begin{aligned}
g_{\hat 0\hat 0}
&=
\left(1+\frac{a^{\hat 1}\xi}{c^2}\right)^2
-\frac{\omega_{\hat 3}^2}{c^2}(\xi^2+\eta^2),\\
g_{\hat 0\hat 1}
&=\frac{\omega_{\hat 3}\eta}{c},
\qquad
g_{\hat 0\hat 2}
=-\frac{\omega_{\hat 3}\xi}{c},
\qquad
g_{\hat 0\hat 3}=0,\\
g_{\hat i\hat j}&=-\delta_{ij},
\end{aligned}
\label{eq:limit_flat_spacetime_metric_sec41}
\end{equation}
This is the local metric of an accelerated observer whose spatial tetrad rotates relative to Fermi–Walker transport. For a circular trajectory in flat spacetime, the corresponding kinematic quantities are
\begin{equation}
a^{\hat 1}=-\gamma^2r_0\Omega_E^2,
\qquad
a=\gamma^2r_0\Omega_E^2,
\qquad
\omega_{\hat 3}=\gamma^2\Omega_E.
\label{eq:limit_flat_kinematics_sec41}
\end{equation}
with the orientation convention adopted in Section~\ref{SubSec3.1}. Thus, the present construction recovers the
accelerated-rotating observer metric in Minkowski
spacetime when the terrestrial gravitational field
is removed.

A second check is provided by the formal limit
\(\beta\rightarrow0\), which removes the boost between the
observer's comoving frame and the local static frame. In this
limit, \(\gamma\rightarrow1\), and the projected curvature
coefficients become
\begin{equation}
\begin{aligned}
\mathcal{E}_1 &= 2m_0 + 6q_0, 
& 
\mathcal{E}_2 &= -m_0 - \frac{3}{2}q_0, 
& 
\mathcal{E}_3 &= -m_0 - \frac{9}{2}q_0, \\
\mathcal{K}_{12} &= m_0 + \frac{9}{2}q_0, 
& 
\mathcal{K}_{13} &= m_0 + \frac{3}{2}q_0, 
& 
\mathcal{K}_{23} &= -2m_0 - 6q_0, \\
\mathcal{C} &= s_0.
\end{aligned}
\label{eq:limit_beta_zero_sec41}
\end{equation}
These are the corresponding curvature components in the local static frame for the adopted terrestrial model. The direct spin contribution remains in \(\mathcal{C}\), even though the boost-dependent mixing terms vanish. This limit is a check of the curvature projection; it should not be interpreted as the actual motion of an observer fixed to Earth's rotating surface.

The source contributions can also be examined separately.
Setting \(J_2=0\) removes the mass-quadrupole terms,
while setting \(J_E=0\) removes the direct
gravitomagnetic spin-dipole contribution. When both
conditions are imposed, the curvature is generated
solely by the mass monopole, and the metric reduces
to the corresponding weak-field, spherically
symmetric result for the chosen observer. Importantly,
setting \(J_E=0\) does not eliminate the kinematic
effects associated with the observer's prescribed
rotation. These reductions allow the separate effects
of the terrestrial mass distribution and angular
momentum to be identified without changing the
observer-adapted coordinate construction.

Finally, the general metric of Section~\ref{Sec2} reduces to the standard local Fermi-coordinate expansion when both the proper acceleration and the tetrad rotation vanish:
\begin{equation}
\begin{aligned}
g_{\hat 0\hat 0} &= 1 - R_{\hat 0\hat i\hat 0\hat j}x^{\hat i}x^{\hat j}, \\
g_{\hat 0\hat i} &= -\frac{2}{3}R_{\hat 0\hat j\hat i\hat k}x^{\hat j}x^{\hat k}, \\
g_{\hat i\hat j} &= -\delta_{ij} - \frac{1}{3}R_{\hat i\hat k\hat j\hat l}x^{\hat k}x^{\hat l}.
\end{aligned}
\label{eq:limit_fermi_expansion_sec41}
\end{equation}
This is a formal limit corresponding to a geodesic observer with a Fermi–Walker transported spatial tetrad. It is not the worldline of an observer fixed to Earth's surface. Its role is to verify that the general local-coordinate construction has the expected Fermi-coordinate limit.

Together, these checks establish the connection between the present metric, the flat-background accelerated-rotating metric, and the standard local curvature expansion. They also clarify that the different limits refer to different observer configurations and should not be conflated.

\subsection{Magnitude of the Terrestrial Contributions}

To assess the characteristic scales of the retained curvature terms, we consider an observer near the Earth's equatorial surface, with
\begin{equation}
r_0 \simeq R_E, 
\qquad 
\theta_0 = \frac{\pi}{2}.
\label{eq:equatorial_observer_position_sec42}
\end{equation}
For the estimates, we use
\begin{equation}
\begin{aligned}
GM_E &\simeq 3.986 \times 10^{14}\ \mathrm{m^3\,s^{-2}}, \\
R_E &\simeq 6.37 \times 10^6\ \mathrm{m}, \\
J_2 &\simeq 1.08 \times 10^{-3}, \\
J_E &\simeq 5.86 \times 10^{33}\ \mathrm{kg\,m^2\,s^{-1}}, \\
\Omega_E &\simeq 7.29 \times 10^{-5}\ \mathrm{rad\,s^{-1}}.
\end{aligned}
\label{eq:terrestrial_constants_sec42}
\end{equation}
The characteristic curvature scales defined in Section~3.3 are then approximately
\begin{equation}
\begin{aligned}
m_0 &\simeq 1.72 \times 10^{-23}\ \mathrm{m^{-2}}, \\
q_0 &\simeq 1.86 \times 10^{-26}\ \mathrm{m^{-2}}, \\
s_0 &\simeq 2.64 \times 10^{-29}\ \mathrm{m^{-2}}.
\end{aligned}
\label{eq:curvature_scales_values_sec42}
\end{equation}
At the level of the direct source scales, these values give
\begin{equation}
m_0 \gg q_0 \gg s_0.
\label{eq:curvature_hierarchy_sec42}
\end{equation}
The quadrupole scale is approximately \(1.08\times10^{-3}\) of the monopole scale, whereas the direct spin-dipole scale is approximately \(1.54\times10^{-6}\) of it.

The tangential speed of an equatorial observer fixed to Earth's surface is
\begin{equation}
v_E = \Omega_E R_E,
\label{eq:tangential_speed_def_sec42}
\end{equation}
so that
\begin{equation}
\beta_E = \frac{\Omega_E R_E}{c} \simeq 1.55 \times 10^{-6}.
\label{eq:beta_E_value_sec42}
\end{equation}

Although this velocity is small compared with \(c\),
the boost-dependent terms are relevant when assessing
the mixed curvature coefficient \(\mathcal{C}\). This
coefficient contains both the direct spin contribution
and a boost-induced monopole contribution, whose
characteristic magnitudes are
\begin{equation}
s_0 \simeq 2.6 \times 10^{-29}\ \mathrm{m^{-2}},
\qquad
3\beta_E m_0 \simeq 7.97 \times 10^{-29}\ \mathrm{m^{-2}}.
\end{equation}
For the adopted orientation of the Earth's rotation
and angular momentum, these contributions have
opposite signs and therefore partially cancel. Since
the boost-induced monopole contribution is
approximately three times larger than the direct
spin contribution, we obtain
\begin{equation}
\mathcal{C}\simeq s_0-3\beta_E m_0
\simeq -5.4\times10^{-29}\ \mathrm{m^{-2}},
\end{equation}
where the comparatively small quadrupole contribution
and terms of order \(\beta_E^2\) have been neglected.

 The quadrupole contribution to this boost-dependent term is smaller, with characteristic magnitude
\begin{equation}
\frac{21}{2}\beta_E q_0 \simeq 3.0 \times 10^{-31}\ \mathrm{m^{-2}}.
\label{eq:quadrupole_boost_magnitude_sec42}
\end{equation}
These comparisons demonstrate why the curvature projection into the comoving frame is important: the magnitude of a contribution in that frame cannot always be inferred from the corresponding source scale alone.

The quadratic rotational contribution to the temporal metric
component is governed by \(\omega_{\hat 3}^2/c^2\). Using the
leading flat-background approximation
\(\omega_{\hat 3}\simeq\Omega_E\) gives
\begin{equation}
\frac{\Omega_E^2}{c^2}
\simeq 5.9\times10^{-26}\ \mathrm{m^{-2}}.
\label{eq:rotational_metric_scale_sec42}
\end{equation}
In addition, the tetrad rotation generates terms linear in
the local spatial coordinates in the temporal-spatial
components of the metric. Their characteristic dimensionless
scale is \(\omega_{\hat 3}\ell/c\), which, using
\(\omega_{\hat 3}\simeq\Omega_E\), gives
\begin{equation}
\frac{\Omega_E\ell}{c}
\simeq 2.4\times10^{-13}
\qquad (\ell=1\ \mathrm{m}).
\end{equation}
Thus, the rotational effects enter the local metric at both
linear and quadratic orders in the spatial distance, through
different metric components. 

The actual value of
\(\omega_{\hat 3}\), determined by the tetrad transport in
Subsection~\ref{SubSec3.1}, should be used in quantitative applications.

The proper-acceleration contribution is characterized by the dimensionless quantity
\begin{equation}
\frac{|a|\ell}{c^2},
\label{eq:acceleration_dimensionless_param_sec42}
\end{equation}
where \(\ell\) is a representative distance from the observer's worldline. For a surface observer whose proper acceleration is of order \(10\ \mathrm{m\,s^{-2}}\), this quantity is approximately
\begin{equation}
\frac{|a|\ell}{c^2} \sim 10^{-16} 
\qquad \text{for} \qquad 
\ell = 1\ \mathrm{m}.
\label{eq:acceleration_estimate_sec42}
\end{equation}
The curvature corrections scale as
\begin{equation}
R_{\hat a\hat b\hat c\hat d}\ell^2.
\label{eq:curvature_correction_scaling_sec42}
\end{equation}
For the monopole curvature scale at the Earth's surface, the corresponding one-metre estimate is of order \(10^{-23}\). These estimates indicate that the acceleration contribution to the local metric can be much larger than the curvature correction over laboratory-scale distances, although the two effects have different coordinate and physical origins.

The numerical values in this subsection are characteristic scale estimates. They do not represent the complete values of the metric corrections, which also depend on the numerical coefficients, the observer's velocity, and the particular metric component. Nor do they directly quantify corrections to an observable. Such corrections must be calculated for a specified physical process or experimental configuration.

\subsection{Physical Interpretation and Possible Applications}

The metric derived in Section~\ref{Sec3} provides a common geometrical framework for describing physical processes near an Earth-attached laboratory. Its principal feature is that the observer's proper acceleration, the rotation of the spatial tetrad relative to Fermi–Walker transport, and the terrestrial spacetime curvature are incorporated within a single local-coordinate construction. This makes it possible to examine their respective contributions without treating the observer's kinematics and the gravitational background as independent additions to the metric.

One possible application concerns the propagation of light in a local terrestrial laboratory. The trajectories of light rays can be determined by imposing the null condition \(ds^2=0\) on the local metric of Section \ref{SubSec3.3} and solving the associated null-geodesic equations. The resulting equations contain contributions associated with the observer's acceleration and tetrad rotation, as well as curvature corrections generated by Earth's mass distribution and angular momentum. This provides a systematic starting point for investigating local light propagation, travel-time differences, and directional effects in an accelerated and rotating laboratory. The relative importance of these contributions depends on the optical configuration and the observable under consideration.

A second application concerns the motion of freely falling test particles relative to the Earth-attached observer. Their trajectories can be described by the geodesic equations constructed from the local metric. In this formulation, the observer-dependent inertial effects and the tidal effects of spacetime curvature enter the same equations. The metric can therefore be used to investigate the local relative motion of freely falling bodies and to formulate comparisons between laboratory-based measurements and idealized freely falling reference systems.

The local metric can also serve as the geometrical background for field equations. For example, a minimally coupled scalar field of mass \(m\) satisfies the covariant Klein–Gordon equation
\begin{equation}
\left(\Box_g + \frac{m^2c^2}{\hbar^2}\right)\Phi = 0,
\label{eq:klein_gordon_sec43}
\end{equation}
where \(\Box_g\) is the covariant d'Alembert operator constructed from the local metric. Substitution of the metric into this equation provides a route to studying scalar-field propagation in the observer-adapted coordinates. Analogous calculations can be performed for electromagnetic and spinor fields, provided that the corresponding connection and tetrad quantities are constructed consistently.

These applications illustrate the role of the derived metric as a starting point for local dynamical and field-theoretic calculations. They should not be interpreted as evidence that each individual metric contribution is experimentally resolvable. Establishing detectability requires specifying an experimental arrangement, deriving the relevant observable, and comparing the predicted correction with instrumental uncertainties and environmental effects.

\subsection{Approximation Scheme and Domain of Validity}

The metric constructed in this work is based on a selected
weak-field model of the terrestrial gravitational field.
The background retains the mass monopole, the independent
mass-quadrupole contribution proportional to \(J_2\), and
the spin-dipole contribution associated with Earth's angular
momentum. The metric includes the gravitoelectric terms at
order \(c^{-2}\) and the gravitomagnetic terms at order
\(c^{-3}\), as specified in Section~2. It is therefore not
a complete first post-Newtonian terrestrial metric. In
particular, nonlinear weak-field contributions, higher mass
and current multipoles, time-dependent multipoles, and
external tidal fields are not included.

The curvature tensor is calculated to first order in the
metric perturbation, and products of weak-field perturbations
are neglected. The transformation to the observer's comoving
frame retains the dependence on the observer's velocity
through the Lorentz boost. Since the projected curvature
components are already first order in the terrestrial
perturbation, the boost parameters entering these components
are evaluated at zeroth order in that perturbation.
Consequently, the boost-dependent curvature terms should be
understood as projections of the retained first-order
curvature, not as a complete higher-order post-Newtonian
calculation.

The velocity dependence of the Lorentz boost is retained exactly in terms of the zeroth-order parameter \(\beta_0=\Omega_E r_0/c\), while the gravitational perturbation is kept only to first order. Thus, terms of order \(h\beta_0^2\) arising from the boost of the linearized curvature are retained, whereas products of gravitational corrections to the boost parameters with the first-order curvature are neglected; independently, the local spatial expansion is truncated at quadratic order.

The observer's proper acceleration and tetrad angular
velocity are determined from the adopted terrestrial metric.
Their expressions therefore contain both flat-background
kinematical contributions and first-order gravitational
corrections. In constructing the local metric, the
acceleration- and rotation-dependent terms are
expanded consistently through first order in the
terrestrial metric perturbation. In particular, products of
gravitational corrections to these kinematical quantities
are neglected, even when the corresponding terms appear
within squared kinematical factors in the compact expression
for the metric.

The local metric is also a spatial expansion about the
observer's worldline. Terms cubic and higher in the local
spatial coordinates have been omitted. Its use therefore
requires the spatial region under consideration to be
sufficiently small that the background curvature and the
observer's kinematical quantities can be represented by the
retained local expansion. In particular, for a
characteristic spatial extent \(\ell\), the dimensionless
quantities
\[
\frac{|a|\ell}{c^2},\qquad
\frac{|\omega|\ell}{c},\qquad
|R_{\hat a\hat b\hat c\hat d}|\ell^2
\]
must remain small. The spatial extent must also be small
compared with the characteristic length scales over which
the curvature, proper acceleration, and tetrad angular
velocity vary appreciably. Finally, the coordinates must
remain within a local region in which the observer-adapted
coordinate construction is nonsingular.

Within these restrictions, the metric provides a systematic
extension of the accelerated-rotating observer framework
from a flat background to a weakly curved terrestrial
spacetime. It incorporates the observer's acceleration and
tetrad rotation together with the leading mass-distribution
and spin contributions of the Earth, and supplies a
geometrical basis for further calculations of local particle
dynamics, light propagation, and field-theoretic processes.

\appendix
\renewcommand{\thesection}{Appendix \Alph{section}}
\section{Cartesian Curvature Evaluation and Tetrad Projection}
\label{App:curvature_projection}

This appendix supplements the curvature calculation in
Subsection~\ref{SubSec3.2}. We first present the Cartesian
derivatives of the terrestrial gravitational potentials at the
equatorial reference event and show how they determine
representative components of the coordinate-basis Riemann
tensor. We then illustrate the Lorentz transformation of the
curvature into the comoving tetrad, including the
velocity-dependent spin and mass contributions. Throughout,
we work within the linearized weak-field approximation adopted
in the main text.

\subsection{Cartesian derivatives of the terrestrial potentials}

We use the Earth-centred Cartesian coordinates \((X,Y,Z)\)
introduced in Subsection~\ref{SubSec3.2}, with
\[
r^2 = X^2+Y^2+Z^2.
\]
The monopole potential is
\[
U_M = \frac{GM_E}{r},
\]
and its first and second derivatives are
\begin{align}
U_{M,i}
&= -\frac{GM_E X_i}{r^3},\\
U_{M,ij}
&= \frac{GM_E}{r^3}
\left(
3\frac{X_iX_j}{r^2}-\delta_{ij}
\right),
\end{align}
where \(X_i=(X,Y,Z)\), and \(i,j\) label Cartesian spatial
coordinates.

Defining
\[
A_Q = GM_EJ_2R_E^2,
\]
we can write the quadrupole potential in Cartesian form as
\[
U_Q = \frac{A_Q}{2}
\left(
\frac{1}{r^3}-\frac{3Z^2}{r^5}
\right).
\]
Its first derivatives are
\[
U_{Q,i}
=
\frac{A_Q}{2}
\left(
-\frac{3X_i}{r^5}
-\frac{6Z\delta_{iZ}}{r^5}
+\frac{15Z^2X_i}{r^7}
\right),
\]
and its second derivatives are
\begin{equation}
\begin{aligned}
U_{Q,ij}
=\frac{A_Q}{2}\Bigg[
&-\frac{3\delta_{ij}}{r^5}
+\frac{15X_iX_j}{r^7}
-\frac{6\delta_{iZ}\delta_{jZ}}{r^5} \\
&+\frac{30Z}{r^7}
\left(\delta_{iZ}X_j+\delta_{jZ}X_i\right)
+\frac{15Z^2\delta_{ij}}{r^7}
-\frac{105Z^2X_iX_j}{r^9}
\Bigg].
\end{aligned}
\end{equation}
At the equatorial reference event,
\((X,Y,Z)=(r_0,0,0)\), these expressions give
\[
\left.U_{M,ij}\right|_0
=
\frac{GM_E}{r_0^3}
\begin{pmatrix}
2&0&0\\
0&-1&0\\
0&0&-1
\end{pmatrix},
\]
and
\[
\left.U_{Q,ij}\right|_0
=
\frac{GM_EJ_2R_E^2}{r_0^5}
\begin{pmatrix}
6&0&0\\
0&-\frac32&0\\
0&0&-\frac92
\end{pmatrix}.
\]
Their sum reproduces the Hessian in
Eq.~\eqref{eq:potential_hessian_sec32}.

For the gravitomagnetic potential, define
\[
K_J = \frac{GJ_E}{2}.
\]
Its nonzero Cartesian components are
\[
W_X = -K_J\frac{Y}{r^3},
\qquad
W_Y = K_J\frac{X}{r^3},
\qquad
W_Z = 0.
\]
For completeness, the second derivatives of a term of the
form \(X_a r^{-3}\) are
\[
\partial_i\partial_j(X_a r^{-3})
=
-\frac{3}{r^5}
\left(
\delta_{ia}X_j+\delta_{ja}X_i+X_a\delta_{ij}
\right)
+\frac{15X_aX_iX_j}{r^7}.
\]
It follows that the derivatives needed for the independent
spin-dependent curvature components at the reference event
are
\[
\left.W_{Y,XX}\right|_0
=\frac{6K_J}{r_0^4},
\qquad
\left.W_{X,XY}\right|_0
=\frac{3K_J}{r_0^4},
\qquad
\left.W_{Y,ZZ}\right|_0
=-\frac{3K_J}{r_0^4}.
\]
Using the mixed-curvature expression in
Eq.~\eqref{eq:mixed_gravitomagnetic_curvature_sec32}, we
therefore obtain
\begin{align}
R_{0112}
&= \frac{2}{c^3}
\left(W_{Y,XX}-W_{X,XY}\right)_0
= \frac{6K_J}{c^3r_0^4},\\
R_{0323}
&= -\frac{2}{c^3}W_{Y,ZZ}\big|_0
= \frac{6K_J}{c^3r_0^4}.
\end{align}
Thus, both components equal
\[
s_0 = \frac{3GJ_E}{c^3r_0^4},
\]
as given in
Eq.~\eqref{eq:independent_spin_curvature_components_sec32}.

\subsection{Representative projections onto the comoving tetrad}

We now illustrate the transformation of the coordinate-basis
curvature components into the observer's comoving
orthonormal frame. We use the eastward Lorentz boost
\(\Lambda_{\hat a}{}^A\) given in
Eq.~\eqref{eq:eastward_boost_matrix_sec32}, with \(\beta\)
and \(\gamma\) evaluated at zeroth order in the terrestrial
gravitational perturbation, as specified in
Subsection~\ref{SubSec3.2}.

Consider first the component
\(R_{\hat0\hat1\hat0\hat1}\). Since the boost acts in the
\(Y\)-direction, its projection involves the coordinate-basis
components \(R_{0101}\), \(R_{1212}\), and \(R_{0112}\).
Using the symmetries of the Riemann tensor, we obtain
\[
R_{\hat0\hat1\hat0\hat1}
=
\gamma^2
\left(
R_{0101}
+\beta^2R_{1212}
-2\beta R_{0112}
\right).
\]
Substituting
\[
R_{0101}=2m_0+6q_0,\qquad
R_{1212}=m_0+\frac92q_0,\qquad
R_{0112}=s_0,
\]
gives
\[
R_{\hat0\hat1\hat0\hat1}
=
\gamma^2
\left[
(2+\beta^2)m_0
+\left(6+\frac92\beta^2\right)q_0
-2\beta s_0
\right],
\]
which reproduces Eq.~\eqref{eq:boosted_R0101_sec32}.
In particular, the term proportional to \(\beta s_0\) arises
from the mixing of the coordinate-basis gravitomagnetic
curvature components with temporal-spatial components under
the boost.

As a second example, consider the mixed component
\(R_{\hat0\hat1\hat1\hat2}\), whose projection is
\[
R_{\hat0\hat1\hat1\hat2}
=
\gamma^2
\left[
(1+\beta^2)R_{0112}
-\beta\left(R_{0101}+R_{1212}\right)
\right].
\]
Substituting the same coordinate-basis components, we find
\begin{equation}
\begin{aligned}
R_{\hat0\hat1\hat1\hat2}
&=
\gamma^2
\left[
(1+\beta^2)s_0
-\beta\left(
2m_0+6q_0+m_0+\frac92q_0
\right)
\right] \\
&=
\gamma^2
\left[
(1+\beta^2)s_0
-\beta\left(3m_0+\frac{21}{2}q_0\right)
\right].
\end{aligned}
\end{equation}
This explains the coefficient \(21/2\): it arises from the
sum of the monopole and quadrupole contributions to
\(R_{0101}\) and \(R_{1212}\) in the boost projection. The
result agrees with Eq.~\eqref{eq:boosted_R0112_sec32}.

The remaining independent comoving curvature components
follow by applying the same projection rule,
Eq.~\eqref{eq:boosted_curvature_sec32}, together with the
algebraic symmetries of the Riemann tensor. Their explicit
expressions are listed in
Eqs.~\eqref{eq:boosted_R0101_sec32}--%
\eqref{eq:boosted_R2323_sec32}. These projected components
are then collected into the curvature coefficients
\(\mathcal E_i\), \(\mathcal K_{ij}\), and \(\mathcal C\) in
Subsection~\ref{SubSec3.3}; the local metric components follow
by direct substitution into the general accelerated-rotating
metric.
\\
\textbf{Acknowledgments}\\
This work was supported by the University of Gonabad.\\
\\\\
\textbf{Data Availability Statement:}\\
No new data were generated or analysed in this study.\\

\end{document}